\documentclass[%
superscriptaddress,
showpacs,preprintnumbers,
amsmath,amssymb,
aps,
prl,
longbibliography,
twocolumn
]{revtex4-1}
\usepackage{ulem}
\usepackage[dvipdfmx]{graphicx} 
\usepackage{dcolumn}
\usepackage{bm}
\usepackage{color}
\usepackage{xcolor}
\usepackage{multibib}
\usepackage[update,prepend]{epstopdf}
\usepackage[colorlinks=true,linkcolor=orange,citecolor=cyan]{hyperref}
\usepackage{threeparttable}

\usepackage{float}

\begin {document}

\title{Distinct transport dynamics and ring-like deposition of chemically patterned nanoparticles in evaporating droplets}

\author{Kazuki Nakada}
\affiliation{Faculty of Mechanical Engineering, Kyoto Institute of Technology, Matsugasaki, Sakyo-ku, Kyoto 606-8585, Japan}

\author{Yusei Kobayashi}
\email{kobayashi@kit.ac.jp}
\affiliation{Faculty of Mechanical Engineering, Kyoto Institute of Technology, Matsugasaki, Sakyo-ku, Kyoto 606-8585, Japan}
\affiliation{High-Performance Simulation Research Center, Kyoto Institute of Technology, Matsugasaki, Sakyo-ku, 606-8585, Kyoto, Japan}

\author{Sota Doniwa}
\affiliation{Faculty of Mechanical Engineering, Kyoto Institute of Technology, Matsugasaki, Sakyo-ku, Kyoto 606-8585, Japan}

\author{Masashi Yamakawa}
\affiliation{Faculty of Mechanical Engineering, Kyoto Institute of Technology, Matsugasaki, Sakyo-ku, Kyoto 606-8585, Japan}
\affiliation{High-Performance Simulation Research Center, Kyoto Institute of Technology, Matsugasaki, Sakyo-ku, 606-8585, Kyoto, Japan}

\begin{abstract}
Nanoparticles with different wettabilities can form either ring-like deposits or dense films as droplets evaporate. We use molecular dynamics simulations to study nanoparticle transport and deposition in evaporating water droplets on a solid substrate. We compare homogeneous, Janus, and two types of triblock nanoparticles with the same size and surface-averaged nanoparticle--water interaction parameter. The three patterned models differ only in the arrangement of their hydrophilic and hydrophobic regions. Homogeneous nanoparticles and triblock nanoparticles with hydrophobic poles have similar mean immersion depths at equilibrium. During evaporation, however, the detached fraction is approximately three times as large for the homogeneous nanoparticles. Among nanoparticles that are initially out of contact with the substrate and do not detach during evaporation, Janus nanoparticles exhibit the smallest mean outward radial displacement. Despite differences in radial transport, all four particle types form ring-like deposits with a density maximum near the initial contact radius. The fraction of deposited particles inside the ring is 51\% for Janus nanoparticles and 36\% for triblock nanoparticles with hydrophilic poles. Particles that first contact the substrate during the second half of evaporation account for most of this difference. Thus, rearranging surface patches at fixed surface composition can change the fraction of particles deposited inside the ring without appreciably shifting the density maximum.
\end{abstract}

\maketitle

\section{INTRODUCTION}
The evaporation of colloidal droplets on solid substrates is important in inkjet printing, coating, and biosensing.~\cite{Langer:ACSAMI:2024,Yamana:AM:2026,Marica:JCIS:2023,Fang:BB:2026} Suspended nanoparticles (NPs) often accumulate at the droplet perimeter during evaporation, giving rise to the coffee-ring effect.~\cite{Deegan:Nature:1997} In coatings containing gold nanorods, this nonuniform distribution can reduce the photothermal response.~\cite{Pyeon:NC:2023} In biosensing, the same effect can be exploited to concentrate proteins at the droplet perimeter.~\cite{Behrouzi:NC:2025}

When the contact line is pinned, an outward capillary flow replenishes the liquid lost to evaporation near the contact line and carries suspended particles toward the droplet perimeter.~\cite{Deegan:Nature:1997} For thin droplets undergoing diffusion-limited evaporation, D'Ambrosio {\it et al.}~\cite{DAmbrosio:JFM:2026} predicted that the radial flow remains outward even when the contact line recedes at a constant contact angle. In this case, the receding contact line leaves behind a nearly uniform deposit. Even for droplets with similar evaporation rates and contact-line dynamics, Yunker {\it et al.}~\cite{Yunker:Nature:2011} found that ellipsoids formed more uniform deposits than spheres. They attributed this difference to capillary attractions between ellipsoids at the liquid--vapor interface that hindered their motion toward the contact line.

The surface chemistry of colloidal particles affects their adsorption at the air--water interface and their transport during evaporation.~\cite{Rey:NC:2022,Kim:CEJ:2024} In molecular dynamics (MD) simulations, Zhang {\it et al.}~\cite{Zhang:JCP:2017} found that the accumulation of NPs at the liquid--vapor interface depended on both the NP--solvent interaction strength and the evaporation rate. Song {\it et al.}~\cite{Song:ACSNano:2026} observed that strongly hydrophobic NPs diffused along the interface and accumulated near the contact line, whereas hydrophilic NPs moved through the liquid toward the substrate as the droplet shrank. For sufficiently small NPs and strong NP--substrate attractions, the strongly hydrophobic NPs formed rings and the hydrophilic NPs formed dense films. Some of the strongly hydrophobic NPs also detached from the interface into the vapor.

Advances in NP synthesis allow precise control over the size and arrangement of chemically distinct surface patches.~\cite{Kim:Nature:2025} In simulations of Janus NPs in liquid argon, Cui {\it et al.}~\cite{Cui:Nanoscale:2021} varied the contrast in NP--liquid interaction strength between the two hemispheres while keeping the surface-averaged interaction parameter fixed. Both the NP diffusion coefficient and the thermal conductivity of the suspension increased with this contrast. At a liquid--vapor interface, the orientation of a Janus particle is coupled to its immersion depth~\cite{Koplik:PRF:2019} and can influence its adhesion to the interface.~\cite{Knapp:ACSAMI:2020} Restricting the rotation of a Janus NP can increase the energy required to detach it from a fluid--fluid interface.~\cite{Cheung:SM:2009} The detachment energy also depends on the number and wettability of the surface patches.~\cite{Rezvantalab:PCCP:2014} It remains unclear whether particles with similar mean immersion depths at equilibrium are equally likely to detach from a receding liquid--vapor interface.

In MD simulations of evaporating droplets, Chen {\it et al.}~\cite{Chen:PRE:2013} observed chain-like aggregates of Janus particles at the droplet perimeter. In drying experiments, Miller {\it et al.}~\cite{Miller:SM:2018} found that the orientation of amphiphilic Janus particles in the resulting aggregates depended on the hydrophobic surface fraction. Less is known about the effects of patch arrangement on the radial transport of particles at fixed surface composition. As the contact line recedes, the area of the substrate covered by the droplet decreases. Particles that first contact the substrate later in evaporation may therefore be deposited closer to the droplet center.

Here, we use MD simulations to investigate the effects of surface patterning on NP detachment, transport, and deposition in evaporating water droplets on a solid substrate. We compare homogeneous, Janus, and two types of triblock NPs with the same size and surface-averaged NP--water interaction parameter. The Janus and triblock NPs have identical surface compositions and differ only in the arrangement of their hydrophilic and hydrophobic regions. Homogeneous NPs and triblock NPs with hydrophobic poles have similar mean immersion depths at equilibrium. During evaporation, however, the detached fraction is approximately three times as large for the homogeneous NPs. Despite differences in radial transport, all four NP types form ring-like deposits with a density maximum near the initial contact radius. The fraction of NPs deposited inside the ring varies with the surface pattern.

\section{MODEL AND METHODS}
\subsection{Simulation Model}
\begin{figure*}[!t]
    \centering
    \includegraphics[width=14.5cm]{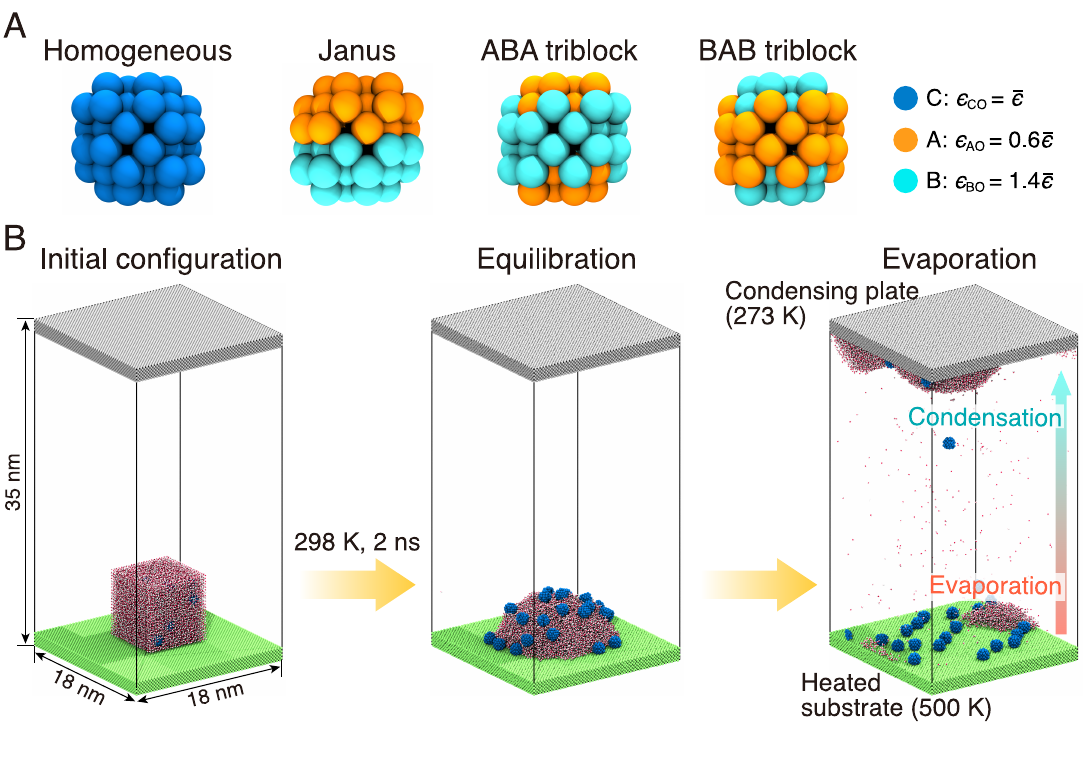}
    \caption{NP models and simulation protocol. (A) Homogeneous, Janus, ABA triblock, and BAB triblock NPs with radius $R_{\rm NP}=0.60\,{\rm nm}$. Blue, orange, and cyan spheres represent C, A, and B beads, respectively. Each patterned NP contains 32 hydrophobic A and 32 hydrophilic B surface beads. The 16 interior C beads are omitted for clarity. The Lennard-Jones energy parameters for the interactions between NP beads and water oxygen atoms are given in units of $\bar{\epsilon}=1.737\times10^{-21}\,{\rm J}$, which is the mean energy parameter for all four NP models. (B) Representative configurations of the initial system, the equilibrated droplet, and the evaporating droplet. Each system contains 29 NPs. The system is equilibrated at $298\,{\rm K}$ for $2\,{\rm ns}$. During evaporation, the target temperatures of the lower substrate and upper condensing plate are $500$ and $273\,{\rm K}$, respectively. Oxygen and hydrogen atoms are shown in red and white, respectively, NPs in blue, the substrate in green, and the condensing plate in gray.}
    \label{fig:system}
\end{figure*}

We considered four NP models: homogeneous, Janus, ABA triblock, and BAB triblock (Fig.~\ref{fig:system}A). Each NP consisted of 80 beads on a face-centered cubic (fcc) lattice with lattice constant $a=0.3615\,{\rm nm}$. The beads occupied lattice sites within a sphere of radius $R_{\rm NP}=0.60\,{\rm nm}$ and each had a mass of $m=1.055\times10^{-25}\,{\rm kg}$. We treated each NP as a rigid body. The four models differed only in the interactions of the 64 surface beads with water.

All beads in a homogeneous NP were of type C. Each patterned NP had 16 interior beads of type C and 32 surface beads of type A and 32 of type B. In Janus NPs, the hydrophobic A beads and hydrophilic B beads occupied opposite hemispheres. In ABA triblock NPs, A beads occupied the two polar regions and B beads occupied the equatorial region. We reversed this arrangement in BAB triblock NPs.

Following Song {\it et al.}~\cite{Song:ACSNano:2026}, we placed a solid substrate at the bottom of the simulation box and a condensing plate at the top (Fig.~\ref{fig:system}B). The box dimensions were $L_x=L_y=18\,{\rm nm}$ and $L_z=35\,{\rm nm}$, with periodic boundary conditions in all three directions. Both plates consisted of beads of mass $m$ on an fcc lattice with lattice constant $a$ and (001) planes parallel to the $xy$ plane. Each system contained the same number of water molecules (approximately 10,500) and $N_{\rm NP}=29$ NPs of a single type. We initially placed the water and NPs in a cube of side length $7\,{\rm nm}$ above the substrate and chose the NP positions and orientations at random. The nominal NP volume fraction in the cube was $7.6\%$.

We used the extended simple point charge (SPC/E) model~\cite{Berendsen:JPC:1987} for water. Water molecules were kept rigid using the SHAKE algorithm~\cite{Ryckaert:JCP:1977}, and intramolecular nonbonded interactions were excluded. All NP and plate beads were uncharged. Electrostatic interactions were computed using the particle--particle particle--mesh (PPPM) method~\cite{Hockney:CP:1988} with a real-space cutoff of $1.20\,{\rm nm}$ and a target relative force accuracy of $10^{-4}$.

The Lennard--Jones (LJ) potential between sites of types $\alpha$ and $\beta$ is given by
\begin{equation}
    U_{\alpha\beta}^{\rm LJ}(r)
    =4\epsilon_{\alpha\beta}
    \left[
    \left(\frac{\sigma_{\alpha\beta}}{r}\right)^{12}
    -\left(\frac{\sigma_{\alpha\beta}}{r}\right)^6
    \right],
    \label{eq:lj}
\end{equation}
where $r$ is the distance between the two sites and $\epsilon_{\alpha\beta}$ and $\sigma_{\alpha\beta}$ are the LJ energy and length parameters, respectively. We truncated the LJ potential at $r_{\rm c}=1.20\,{\rm nm}$ without shifting it and applied no tail corrections. Table~\ref{tab:lj_parameters} lists the LJ parameters.

Following the approach of Cui {\it et al.}~\cite{Cui:Nanoscale:2021}, we set the LJ energy parameters for interactions between NP beads and water oxygen atoms to
\begin{equation}
    \epsilon_{\rm AO}=(1-\delta)\bar{\epsilon},
    \quad
    \epsilon_{\rm BO}=(1+\delta)\bar{\epsilon},
    \quad
    \epsilon_{\rm CO}=\bar{\epsilon},
    \label{eq:surface_affinity}
\end{equation}
where $\delta$ controls the contrast between the affinities of A and B beads for water. We used $\bar{\epsilon}=1.737\times10^{-21}\,{\rm J}$ and $\delta=0.4$. We use the terms hydrophobic and hydrophilic to describe the affinities of A and B beads for water relative to that of C beads. Since each patterned NP contains equal numbers of A and B surface beads, the surface-averaged bead--oxygen energy parameter is $\bar{\epsilon}$ for all four models.

The LJ parameters for NP--plate and interparticle interactions were the same for all NP bead types. We set $\epsilon_{\rm SN}=4\,\bar{\epsilon}$ for interactions with the solid plates and $\epsilon_{\rm NN}=0.04\,\bar{\epsilon}$ for interactions between beads in different NPs, where S denotes a plate bead and N denotes any NP bead. The latter value was chosen to limit direct attractions between NPs. LJ interactions involving hydrogen atoms or between plate beads were excluded.

\begin{table}[!t]
\centering
\begin{threeparttable}
\caption{Lennard--Jones parameters used in the simulations.}
\label{tab:lj_parameters}
\begin{tabular*}{\linewidth}
{@{\extracolsep{\fill}}lcc}
\hline
Site pair\tnote{a}
& $\sigma_{\alpha\beta}$ (${\rm nm}$)
& $\epsilon_{\alpha\beta}$ ($10^{-21}\,{\rm J}$) \\
\hline
O--O          & 0.3166 & 1.079   \\
S--O          & 0.2753 & 2.154   \\
A--O          & 0.2753 & 1.042   \\
B--O          & 0.2753 & 2.432   \\
C--O          & 0.2753 & 1.737   \\
S--N          & 0.2340 & 6.948   \\
N--N\tnote{b} & 0.2340 & 0.06948 \\
S--S          & 0.2340 & 0       \\
\hline
\end{tabular*}
\begin{tablenotes}[flushleft]
\footnotesize
\item[a] O denotes a water oxygen atom, S a bead in either solid plate, and N any NP bead (A, B, or C). A and B denote hydrophobic and hydrophilic surface beads, respectively. C denotes an interior bead in a patterned NP or any bead in a homogeneous NP.
\item[b] Applies to beads in different NPs.
\end{tablenotes}
\end{threeparttable}
\end{table}

\subsection{Simulation Protocol}
We performed all MD simulations using LAMMPS~\cite{Thompson:JPCM:2022,Plimpton:jcp:1995} with GPU acceleration~\cite{Brown:cpc:2011}. We equilibrated each system at $298\,{\rm K}$ with both solid plates held fixed. The water and NPs were coupled to separate Nos\'e--Hoover thermostats. For the first $5\,{\rm ps}$, we used a time step of $0.5\,{\rm fs}$ and a thermostat damping time of $50\,{\rm fs}$. We then increased the time step to $1\,{\rm fs}$ and the damping time to $100\,{\rm fs}$ and continued the simulation for $2\,{\rm ns}$. During this period, the water formed a sessile droplet on the substrate (Fig.~\ref{fig:system}B). We monitored the potential energy and droplet contact angle to assess equilibration.

During evaporation, the beads in both solid plates were tethered to their positions at the end of equilibration by harmonic springs with a spring constant of $K=34.97\,{\rm J\,m^{-2}}$. We coupled the two plates to separate Langevin thermostats with a damping time of $100\,{\rm fs}$. The target temperature of the substrate was increased linearly from $298$ to $500\,{\rm K}$ over $10\,{\rm ps}$ and held at $500\,{\rm K}$ thereafter, while that of the condensing plate was fixed at $273\,{\rm K}$. No thermostat was applied directly to the water or NPs. We defined $t=0$ as the end of the heating ramp and continued each simulation for $4\,{\rm ns}$ with a time step of $1\,{\rm fs}$. We recorded the coordinates of all sites every $5\,{\rm ps}$. We performed five independent simulations for each NP type.

\subsection{Droplet Geometry and Nanoparticle Immersion}
Following Wang and Wu~\cite{Wang:SM:2013}, we used the centrosymmetry parameter (CSP) to identify water molecules at the liquid--vapor interface. For each oxygen atom, we considered its 16 nearest oxygen neighbors and calculated
\begin{equation}
    {\rm CSP}=\sum_{k=1}^{8}s_{(k)},
    \label{eq:csp}
\end{equation}
where $s_{(k)}$ is the $k$th smallest value of $|{\bf d}_j+{\bf d}_l|^2$ among all 120 distinct pairs of neighbors. Here, ${\bf d}_j$ and ${\bf d}_l$ are the displacement vectors from the central oxygen atom to neighbors $j$ and $l$, respectively. We classified water molecules with ${\rm CSP}>0.30\,{\rm nm}^2$ as interfacial molecules.

We approximated the droplet by a spherical cap and fitted a circle of radius $R_{\rm fit}$ to the liquid--vapor interface in the $r$--$z$ plane. We took the substrate surface to be the plane parallel to the $xy$ plane through the uppermost substrate bead. The intersection of the fitted profile with this plane gave the contact radius $R_{\rm c}$ and the contact angle $\theta_{\rm c}$, measured through the liquid. For all equilibrium averages, we used the final $0.5\,{\rm ns}$ of equilibration and excluded frames for which the root-mean-square error of the fit exceeded $0.30\,{\rm nm}$. We averaged $R_{\rm c}$ and $\theta_{\rm c}$ over the remaining frames in each simulation.

We defined the immersion parameter $D_{\rm imm}$ as the signed distance of the NP center of mass from the fitted spherical surface,
\begin{equation}
    D_{\rm imm}=d-R_{\rm fit},
    \label{eq:immersion}
\end{equation}
where $d$ is the distance between the NP center of mass and the center of the fitted sphere. Negative and positive values of $D_{\rm imm}$ indicate that the NP center of mass lies on the liquid and vapor sides of the interface, respectively. More negative values of $D_{\rm imm}$ correspond to deeper immersion in the liquid. We considered a NP to be at the interface if $|D_{\rm imm}|\leq R_{\rm NP}$. For each interfacial NP, we also counted the number $N_{\rm w}$ of water oxygen atoms within $1.0\,{\rm nm}$ of its center of mass.

At equilibrium, we averaged $D_{\rm imm}$ and $N_{\rm w}$ for each NP over the frames in which it was at the interface. Each NP that met this criterion at least once contributed equally to the mean for that simulation. During evaporation, we instead averaged $D_{\rm imm}$ over the NPs at the interface in each frame, applying the same cutoff of $0.30\,{\rm nm}$ to the fit error.

\subsection{Nanoparticle Detachment, Transport, and Deposition}
We defined the drying time $t_{\rm dry}$ as the first recorded time at which 16 or fewer water molecules remained in the liquid phase. We normalized time by the drying time of each droplet.

We measured the height $r_z$ of each NP center of mass relative to the substrate surface. We classified a NP as detached if $r_z\geq10\,{\rm nm}$ in five consecutive frames spaced $5\,{\rm ps}$ apart. We took the start of the first such sequence as the detachment time. Of the $N_{\rm NP,0}$ NPs with $r_z<10\,{\rm nm}$ at $t=0$, we counted the number $N_{\rm det}(t)$ that had detached by time $t$. The cumulative detached fraction was $N_{\rm det}(t)/N_{\rm NP,0}$.

We defined the radial displacement as $\Delta r_{xy}(t)=r_{xy}(t)-r_{xy}(0)$, where $r_{xy}(t)$ is the distance of the NP center of mass from the initial droplet axis. We considered a NP to be in contact with the substrate if $r_z\leq0.65\,{\rm nm}$. For the transport analysis, we excluded NPs in contact with the substrate at $t=0$ and those that detached at any time during evaporation. We averaged $r_z$ and $\Delta r_{xy}$ over the remaining NPs at each time and linearly interpolated the resulting curves onto a common grid of normalized times before averaging over the five simulations.

To locate the center of each deposit, we fitted a circle to the final positions of the deposited NPs projected onto the $xy$ plane. We determined the center and radius by minimizing the sum of the squared radial deviations from the circle. We defined $r_{\rm final}$ as the in-plane distance from the fitted center to the final center of mass of each NP.

We calculated the normalized areal number density of deposited NPs in concentric annuli of width $\Delta r=1.0\,{\rm nm}$ as
\begin{equation}
    f(r)=\frac{n(r)}{2\pi r\Delta r N_{\rm dep}},
    \label{eq:radial_density}
\end{equation}
where $n(r)$ is the number of NPs in the annulus centered at radius $r$ and $N_{\rm dep}$ is the total number of deposited NPs in each simulation. We averaged the profiles over the five independent simulations. Error bars for the equilibrium properties and density profiles indicate the sample standard deviation across simulations.

For each deposited NP, we recorded the time $t_{\rm dep}$ at which it first contacted the substrate. We assigned $t_{\rm dep}=0$ to NPs already in contact with the substrate at $t=0$. For the remaining NPs, we calculated the fraction that had contacted the substrate by time $t$ and averaged this fraction over the five independent simulations.

We divided the deposited NPs into four groups according to their normalized time of first contact ($t_{\rm dep}/t_{\rm dry}=0$, $0<t_{\rm dep}/t_{\rm dry}\leq0.25$, $0.25<t_{\rm dep}/t_{\rm dry}\leq0.50$, and $t_{\rm dep}/t_{\rm dry}>0.50$). We calculated the contribution of each group to the density profile using Eq.~\eqref{eq:radial_density}, with $n(r)$ restricted to NPs in that group and $N_{\rm dep}$ common to all four groups.

\section{RESULTS AND DISCUSSION}
\subsection{Nanoparticles at the Liquid--Vapor Interface}
\begin{figure*}[!h]
    \centering
    \includegraphics[width=14.5cm]{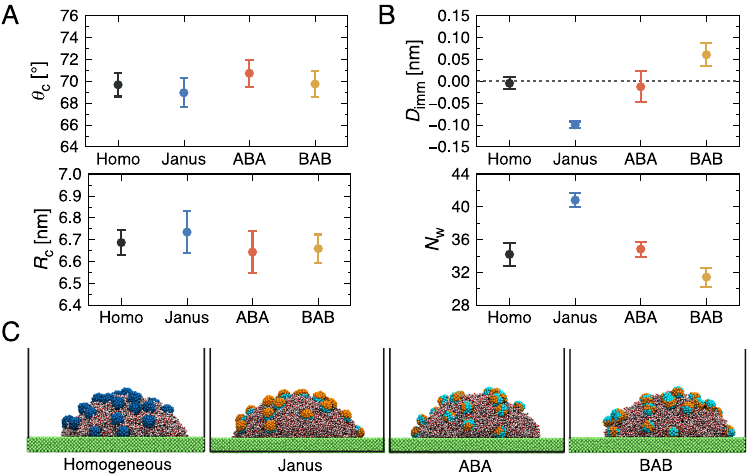}
    \caption{Equilibrium droplet geometry and NP configurations. (A) Contact angle $\theta_{\rm c}$ (upper) and contact radius $R_{\rm c}$ (lower) of droplets containing the four types of NPs. (B) Mean immersion parameter $D_{\rm imm}$ (upper) and mean number $N_{\rm w}$ of water oxygen atoms within $1.0\,{\rm nm}$ of each NP center of mass (lower). Negative and positive values of $D_{\rm imm}$ correspond to NP centers on the liquid and vapor sides of the interface, respectively. The horizontal dashed line indicates $D_{\rm imm}=0$. The data in (A) and (B) were obtained from the final $0.5\,{\rm ns}$ of equilibration and averaged over five independent simulations. Error bars indicate the standard deviation of the five simulation averages. (C) Representative side views of the equilibrated droplets. NP beads are colored as in Fig.~\ref{fig:system}A. Oxygen and hydrogen atoms are shown in red and white, respectively, and the substrate is shown in green.}
    \label{fig:equil}
\end{figure*}

We first examined how the arrangement of hydrophilic and hydrophobic surface beads affected the equilibrium positions of the NPs at the liquid--vapor interface. The equilibrium droplet shape was nearly independent of the surface pattern (Fig.~\ref{fig:equil}A,C). For all four types of NPs, the mean contact angle was $\theta_{\rm c}\approx70^\circ$ and the mean contact radius was $R_{\rm c}\approx6.7\,{\rm nm}$.

The immersion depth of the NPs, however, varied appreciably with the surface pattern (Fig.~\ref{fig:equil}B). The largest difference in immersion depth was between Janus and BAB triblock NPs, even though both had the same proportions of hydrophilic and hydrophobic surface beads. On average, the centers of mass of Janus NPs lay on the liquid side of the interface ($D_{\rm imm}\approx-0.10\,{\rm nm}$), whereas those of BAB triblock NPs lay on the vapor side ($D_{\rm imm}\approx0.06\,{\rm nm}$). Consistent with their greater immersion depth, Janus NPs had approximately 30\% more water molecules within $1.0\,{\rm nm}$ of their centers of mass than did BAB triblock NPs. Homogeneous and ABA triblock NPs had similar mean immersion parameters ($D_{\rm imm}\approx0$) and numbers of nearby water molecules ($N_{\rm w}\approx35$). Both quantities were intermediate between the values for Janus and BAB triblock NPs.

\subsection{Nanoparticle Detachment during Evaporation}
For the three types of patterned NPs, the fraction that detached during evaporation decreased with increasing immersion depth at equilibrium (Figs.~\ref{fig:equil}B and \ref{fig:evap}A). Approximately 17\% of the BAB triblock NPs detached, compared with 9\% of the ABA triblock NPs and 6\% of the Janus NPs. Homogeneous NPs deviated markedly from this trend. Although homogeneous and ABA triblock NPs had similar equilibrium values of $D_{\rm imm}$ and $N_{\rm w}$, the fraction that detached was three times as large for homogeneous NPs (27\%).

To determine whether the immersion depths of homogeneous and ABA triblock NPs differed during drying, we tracked both $D_{\rm imm}$ and the cumulative fraction of detached NPs $N_{\rm det}/N_{\rm NP,0}$ as functions of time (Fig.~\ref{fig:evap}A). In all four systems, most detachment events occurred during the first half of evaporation. By $t/t_{\rm dry}\approx0.35$, where $t_{\rm dry}$ is the drying time, the difference between the detached fractions of homogeneous and ABA triblock NPs had nearly reached its final value. The difference in their mean immersion depths became more pronounced only later in evaporation, when few additional NPs detached.

Thus, the mean immersion depth and the number of nearby water molecules alone do not fully account for the differences in detachment. The population of interfacial NPs changed during evaporation, so the mean $D_{\rm imm}$ at a given time need not reflect the immersion depths of individual NPs immediately before detachment. Moreover, $N_{\rm w}$ does not distinguish between water molecules near hydrophilic and hydrophobic regions of the NP surface. For a patterned NP, the relative exposure of hydrophilic and hydrophobic beads to water depends on both its orientation and its immersion depth. Two NPs with similar $D_{\rm imm}$ and $N_{\rm w}$ may therefore differ in their interactions with water even if their mean bead--oxygen Lennard--Jones energy parameters are identical.

\subsection{Nanoparticle Transport during Evaporation}
\begin{figure*}[t]
    \centering
    \includegraphics[width=14.5cm]{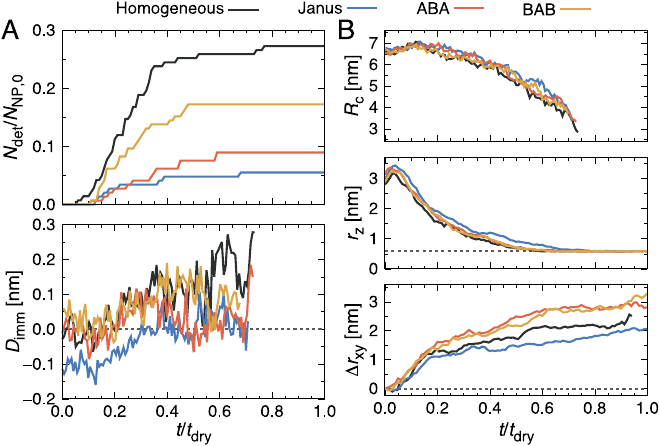}
    \caption{NP detachment and transport during droplet evaporation. (A) Cumulative fraction of detached NPs $N_{\rm det}/N_{\rm NP,0}$ (upper) and mean immersion parameter $D_{\rm imm}$ (lower). Here, $N_{\rm NP,0}$ is the number of NPs that had not detached at the onset of evaporation. At each time, $D_{\rm imm}$ was averaged over NPs satisfying $|D_{\rm imm}|\leq R_{\rm NP}$. The horizontal dashed line indicates $D_{\rm imm}=0$. (B) Contact radius $R_{\rm c}$ (upper), mean height $r_z$ of the NP centers of mass above the substrate (middle), and mean radial displacement $\Delta r_{xy}$ of the NPs (lower). NPs already in contact with the substrate at the onset of evaporation and those that subsequently detached from the droplet were excluded from the calculations of $r_z$ and $\Delta r_{xy}$. The horizontal dashed lines indicate $r_z=R_{\rm NP}=0.60\,{\rm nm}$ and $\Delta r_{xy}=0$. Time is normalized by the drying time $t_{\rm dry}$ of each droplet. The curves represent averages over five independent simulations.}
    \label{fig:evap}
\end{figure*}

The surface pattern had little effect on the evolution of the droplet contact radius $R_{\rm c}$ (Fig.~\ref{fig:evap}B). In all four systems, $R_{\rm c}$ increased slightly as the droplets spread and then decreased as the contact line receded. The mean drying time was approximately $3.7\,{\rm ns}$ in each system.

We tracked NPs that were initially out of contact with the substrate and did not detach from the droplet during evaporation. Their mean height $r_z$ above the substrate initially increased slightly and then decreased (Fig.~\ref{fig:evap}B). For much of the drying process, Janus NPs remained farther from the substrate, on average, than the other three types of NPs. For example, at $t/t_{\rm dry}=0.6\,r_z$ was approximately $0.8\,{\rm nm}$ for Janus NPs, whereas it was already close to the NP radius $R_{\rm NP}=0.6\,{\rm nm}$ in the other three systems.

Janus NPs also exhibited the smallest mean outward displacement. Even as the contact line receded, the mean radial displacement $\Delta r_{xy}$ of the NPs relative to their initial radial positions continued to increase in all four systems for much of the drying process (Fig.~\ref{fig:evap}B). At $t/t_{\rm dry}=0.7\Delta r_{xy}$ was approximately $1.6\,{\rm nm}$ for Janus NPs, $2.1\,{\rm nm}$ for homogeneous NPs, and $2.7$--$2.8\,{\rm nm}$ for both types of triblock NPs. The two types of triblock NPs thus exhibited similar mean radial displacements, although the detached fraction was nearly twice as large for BAB as for ABA triblock NPs.

\subsection{Final Deposition Patterns}
\begin{figure*}[t]
    \centering
    \includegraphics[width=14.5cm]{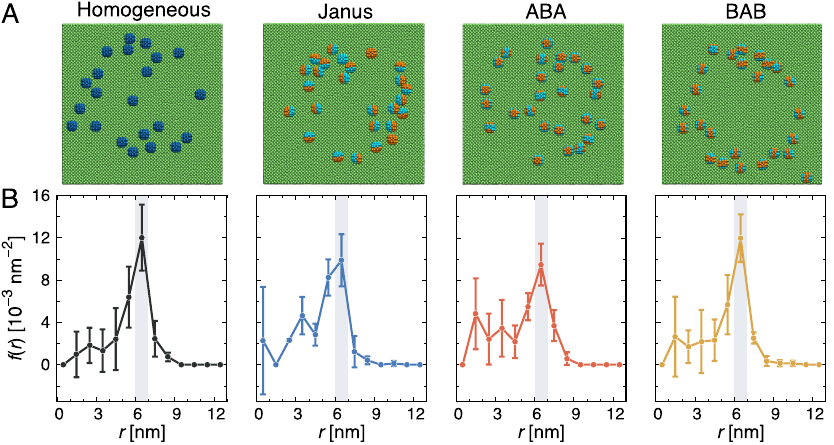}
    \caption{Final NP deposition patterns. (A) Representative top views of the NP deposits after complete evaporation of the droplets. NP beads are colored as in Fig.~\ref{fig:system}A, and the substrate is shown in green. (B) Radial profiles of the normalized areal number density $f(r)$ of deposited NPs. The number of NPs in each annulus of width $1.0\,{\rm nm}$ was divided by the area of the annulus and the total number of deposited NPs in each simulation. Symbols and error bars indicate the means and standard deviations across five independent simulations, respectively. Lines are guides to the eye. The shaded regions indicate $6\,{\rm nm}\leq r<7\,{\rm nm}$.}
    \label{fig:deposit}
\end{figure*}

Although the extent of radial transport varied with the surface pattern, all four types of NPs formed ring-like deposits (Fig.~\ref{fig:deposit}A). Consistent with the differences in the detached fractions, the mean number of NPs deposited per droplet ranged from approximately 21 for homogeneous NPs to 27 for Janus NPs. To compare the radial distributions, we calculated the areal number density in concentric annuli of width $1\,{\rm nm}$ and normalized it by the total number of deposited NPs $N_{\rm dep}$ in each simulation.

In all four systems, the normalized density profile $f(r)$ averaged over five independent simulations peaked in the annulus $6\,{\rm nm}\leq r<7\,{\rm nm}$ (Fig.~\ref{fig:deposit}B). The peak thus lay near the initial contact radius of the droplet (Fig.~\ref{fig:evap}B). The density also peaked in this annulus in 17 of the 20 individual simulations. The mean number of NPs in this annulus ranged from 10 to 12 per droplet across the four systems.

The number of NPs inside the ring ($r<6\,{\rm nm}$) varied more among the four systems. For example, the interior contained an average of 14.0 Janus NPs per droplet, compared with 8.6 BAB triblock NPs. This difference could partly reflect the larger total number of Janus NPs deposited per droplet. However, the difference persisted after normalization by $N_{\rm dep}$. The mean fraction of deposited NPs inside the ring was $(51\pm8)\%$ for Janus NPs and $(36\pm7)\%$ for BAB triblock NPs, where the uncertainties denote the standard deviations over five independent simulations.

\subsection{Time of First Substrate Contact and Final Radial Position}
\begin{figure*}[t]
    \centering
    \includegraphics[width=14.5cm]{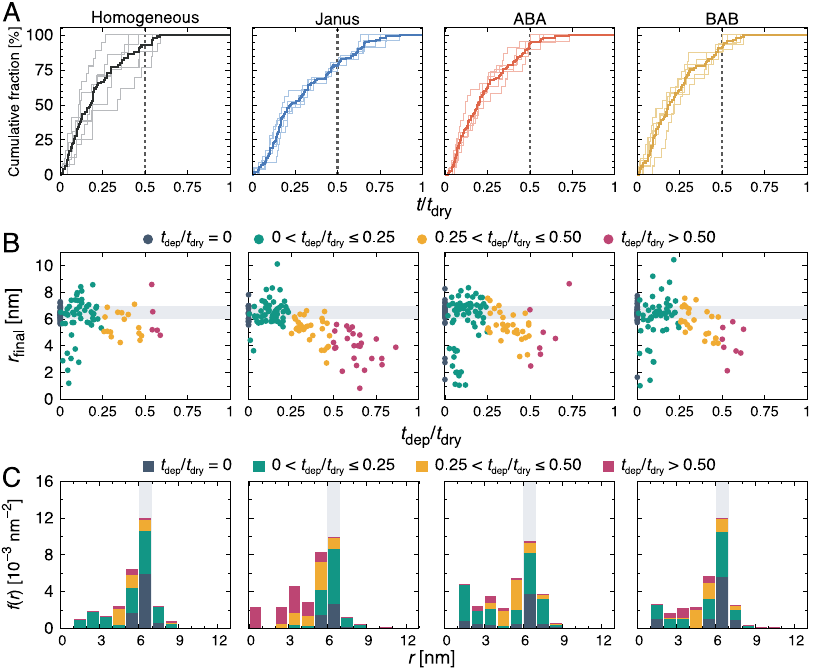}
	\caption{NP deposition during evaporation. (A) Cumulative fraction of deposited NPs that had contacted the substrate by time $t$ as a function of the normalized time $t/t_{\rm dry}$. NPs initially in contact with the substrate are excluded. Thin and thick lines represent individual simulations and the mean over five independent simulations, respectively. The vertical dashed lines indicate $t/t_{\rm dry}=0.5$. (B) Final radial position $r_{\rm final}$ of each deposited NP as a function of the normalized time of first substrate contact $t_{\rm dep}/t_{\rm dry}$. Each symbol represents one NP. Data from five independent simulations are shown for each NP type. (C) Contributions of NPs grouped by their time of first substrate contact to the normalized areal number density $f(r)$ in Fig.~\ref{fig:deposit}B. The contributions are averaged over five independent simulations. In (B) and (C), colors indicate the normalized time of first substrate contact. NPs initially in contact with the substrate are assigned $t_{\rm dep}=0$. The shaded regions indicate $6\,{\rm nm}\leq r<7\,{\rm nm}$.}
    \label{fig:deposition}
\end{figure*}

The larger fraction of Janus NPs deposited inside the ring may be related to their greater mean height above the substrate during evaporation (Fig.~\ref{fig:evap}B). As the contact line recedes, the area of the substrate covered by the droplet decreases. NPs that reach the substrate later may therefore be deposited closer to the center. To test this possibility, we determined the time $t_{\rm dep}$ at which each deposited NP first contacted the substrate. Among the deposited NPs initially out of contact with the substrate, 22\% of the Janus NPs first made contact during the second half of evaporation, compared with 7--10\% of the other three types (Fig.~\ref{fig:deposition}A).

Figure~\ref{fig:deposition}B shows the final radial position $r_{\rm final}$ of each deposited NP as a function of the normalized time of first contact $t_{\rm dep}/t_{\rm dry}$. In Figs.~\ref{fig:deposition}B and \ref{fig:deposition}C, we assigned $t_{\rm dep}=0$ to NPs already in contact with the substrate at the onset of evaporation. Janus NPs that contacted the substrate later tended to lie closer to the center of the deposit. All 25 Janus NPs with $t_{\rm dep}/t_{\rm dry}>0.5$ were deposited inside the ring, as were all eight BAB triblock NPs that first contacted the substrate during the same period.

To quantify the contribution of these late arrivals to the difference between the two deposits, we grouped the NPs inside the ring by their time of first contact and divided the number in each group by $N_{\rm dep}$. NPs deposited inside the ring with $t_{\rm dep}/t_{\rm dry}\leq0.5$ accounted for similar fractions of the Janus and BAB triblock deposits (33\% and 29\%, respectively). For $t_{\rm dep}/t_{\rm dry}>0.5$, the corresponding fractions were 18\% and 7\%. Thus, NPs that first reached the substrate during the second half of evaporation accounted for most of the difference between the two systems in the fraction deposited inside the ring.

In contrast, NPs that contacted the substrate early in evaporation contributed most to the density peak near the initial contact radius (Fig.~\ref{fig:deposition}C). In all four systems, NPs with $t_{\rm dep}/t_{\rm dry}\leq0.25$ accounted for 86--88\% of the mean density in the annulus $6\,{\rm nm}\leq r<7\,{\rm nm}$. For Janus NPs, those already in contact with the substrate at the onset of evaporation contributed 27\% of the peak density, whereas those that first made contact during the first quarter of evaporation contributed 60\%. For BAB triblock NPs, the contributions of the two groups were comparable (46\% and 41\%, respectively).

The large contribution of early arrivals to the peak density could simply reflect the number of NPs that reached the substrate early in evaporation. After excluding NPs initially in contact with the substrate, we compared the fractions deposited in the ring for two groups of NPs. The first group contacted the substrate during the first quarter of evaporation ($0<t_{\rm dep}/t_{\rm dry}\leq0.25$), whereas the second group first made contact later ($t_{\rm dep}/t_{\rm dry}>0.25$). For Janus NPs, 56\% of the first group and 13\% of the second group were deposited in the ring. The corresponding fractions for BAB triblock NPs were 48\% and 22\%. For both particle types, the fraction deposited in the ring was higher for the first group in all five simulations. This trend persisted when we varied the cutoff from 0.25 to 0.20 or 0.30. For homogeneous and ABA triblock NPs, the same trend was apparent in the pooled data but was less consistent across individual simulations.

We also compared the time of first substrate contact with the time at which the contact radius decreased to $6\,{\rm nm}$, the inner radius of the ring. For each droplet, we estimated the latter time by linear interpolation between two successive measurements that bracketed $R_{\rm c}=6\,{\rm nm}$ as the contact radius decreased from its maximum (Fig.~\ref{fig:evap}B). Across the four systems, NPs that had contacted the substrate by this time accounted for 90--96\% of the peak density. For example, 72\% of the deposited Janus NPs had reached the substrate by this time and accounted for 96\% of the peak density.

Song {\it et al.}~\cite{Song:ACSNano:2026} proposed that small hydrophobic NPs formed rings because they accumulated at the contact line faster than it receded. The predominance of early arrivals in the ring is consistent with this interpretation. Our analysis does not, however, establish where the NPs first contacted the substrate or how far they moved after contact.

The difference between the Janus and BAB triblock deposits was most pronounced inside the ring. This difference arose primarily from the larger number of Janus NPs that first reached the substrate during the second half of evaporation. Thus, rearranging the hydrophilic and hydrophobic regions at fixed surface composition altered the fraction of NPs deposited inside the ring, while the density maximum remained near the initial contact radius.

\section{CONCLUSIONS}
We used MD simulations to study the transport and deposition of homogeneous, Janus, ABA triblock, and BAB triblock NPs in evaporating water droplets. All four models had the same particle size and surface-averaged NP--water interaction parameter. The three patterned models had identical surface compositions and differed only in the arrangement of their hydrophilic and hydrophobic regions.

For the patterned NPs, the fraction that detached during evaporation decreased with increasing immersion depth at equilibrium. This trend did not extend to homogeneous NPs. Although homogeneous and ABA triblock NPs had similar mean immersion depths and numbers of nearby water molecules at equilibrium, the detached fraction was approximately three times as large for homogeneous NPs. The difference in their mean immersion depths became more pronounced only after most detachment events had occurred.

Among NPs that were initially out of contact with the substrate and did not detach during evaporation, the mean outward radial displacement was smallest for Janus NPs and largest for the two types of triblock NPs. Despite these differences, all four NP types formed ring-like deposits with a density maximum near the initial contact radius. NPs that had contacted the substrate before the contact radius fell below the inner radius of the ring contributed most to the peak density. The fraction of deposited NPs inside the ring, however, was 51\% for Janus NPs and 36\% for BAB triblock NPs. Most of this difference could be traced to particles that first reached the substrate during the second half of evaporation.

Our results show that the equilibrium immersion depth alone is insufficient to account for NP detachment during evaporation. Rearranging hydrophilic and hydrophobic regions at fixed surface composition can alter the fraction of NPs deposited inside the ring without appreciably shifting the density maximum.

\begin{acknowledgments}
Y.K. acknowledges JSPS KAKENHI Grant No.~JP24K17216 and the support of KIT Grants-in-Aid for Early-Career Scientists. S.D. was supported by Fuji Seal Foundation. 
\end{acknowledgments}


\bibliography{cite} 

\clearpage



\end{document}